\documentclass[a4paper,12pt,fleqn]{cas-dc}

\usepackage{microtype}
\usepackage[numbers,sort&compress]{natbib}
\usepackage{amsmath,amssymb,amsfonts}
\usepackage{graphicx}
\usepackage{booktabs}
\usepackage{hyperref}
\usepackage{cuted}

\begin{document}
	\let\WriteBookmarks\relax
	\def\floatpagepagefraction{1}
	\def\textpagefraction{.001}
	
	\shorttitle{Accelerating Four-Phonon Scattering Matrix Calculations via Fourier Interpolation}
	
	
	\title [mode = title]{Accelerating Four-Phonon Scattering Matrix Calculations via Fourier Interpolation}
	\nonumnote{%
    \textcopyright~2026. This manuscript version is made available under the
    \href{https://creativecommons.org/licenses/by-nc-nd/4.0/}
    {CC BY-NC-ND 4.0} license.
    The final published version is available at \url{https://doi.org/10.1016/j.ijheatmasstransfer.2026.130003}.
    }
    
	\author[1]{Huan Wu}[orcid=0000-0002-7531-1116]
	\cormark[1]
	\ead{huanwu@asu.edu}
	\credit{Conceptualization, Methodology, Formal Analysis, Code Development, Writing - original draft, review & editing}
	
	\affiliation[1]{organization={School for Engineering of Matter, Transport and Energy, Arizona State University},
		city={Tempe},
		postcode={85287}, 
		state={AZ},
		country={USA}}

	\cortext[1]{Corresponding author}
	
	\begin{abstract}
		First-principles predictions of higher-order anharmonic phonon scatterings, i.e., four-phonon processes, are essential for understanding thermal transport in materials with large acoustic--optical phonon energy gaps, strong anharmonicity, or ultrahigh operating temperatures. However, enumerating all interacting quartets across dense Brillouin zone grids incurs heavy computational demands. In addition, in ultrahigh-thermal-conductivity materials, non-equilibrium distribution shifts and inter-mode energy exchange necessitates evaluating the scattering matrix beyond the relaxation time approximation. Here, we develop a Fourier interpolation scheme that drastically reduces this computational burden without sacrificing physical precision. Our method evaluates the scattering matrix on a coarsened mesh, and interpolates it onto dense grids using detailed balance and a two-step discrete Fourier transform. Benchmark calculations demonstrate up to a two-order-of-magnitude reduction in CPU time---achieving a 150-fold speedup with a relative thermal conductivity error of only 3.5\%, or a 25-fold speedup with a finer error of just 0.25\%. This framework substantially lowers the computational cost of four-phonon scattering matrix calculations, rendering exact four-phonon transport predictions more efficient and accessible.
	\end{abstract}
	
	
	\maketitle
	
	\section{Introduction}\label{sec:intro}
	
	In recent years, higher-order anharmonic phonon-phonon interactions, specifically four-phonon scattering, have been widely investigated and recognized as an indispensable mechanism in first-principles thermal transport modeling~\cite{BAs_2017_PRB,LINDSAY2018,JAP2019,ASME}. Traditionally, lattice thermal conductivity calculations relied exclusively on three-phonon scattering processes. However, extensive studies across various material systems demonstrate that four-phonon processes can significantly influence thermal transport in many semiconductors and insulators~\cite{PhysRevB.100.245203,4ph_2020_PRX,PhysRevX.10.041029}.
	
	While three-phonon processes traditionally account for intrinsic thermal resistance, four-phonon scattering becomes essential across several conditions. In materials with a large acoustic--optical ($a$--$o$) phonon energy gap, three-phonon decay channels are heavily suppressed by energy and momentum conservation selection rules~\cite{BAs_2013_PRL,BAs_2017_PRB,TaN_2021_PRL}, rendering four-phonon scattering processes indispensable for accurate thermal transport predictions. Additionally, in strongly anharmonic crystals, higher-order potential non-parabolicities substantially enhance four-phonon interaction strengths~\cite{PbTe_2018_APL,YiXia_2020_PRL}. At elevated and ultrahigh operating temperatures, four-phonon scattering rates scale quadratically with temperature ($\sim T^2$) compared to the linear scaling ($\sim T$) of three-phonon processes, rapidly emerging as a non-negligible source of phonon scatterings~\cite{4ph_2016_PRB}. Consequently, explicitly incorporating four-phonon interactions is crucial for predictive thermal transport modeling in these situations.
	
	Despite its theoretical necessity, first-principles evaluation of four-phonon scattering matrix elements presents an immense computational barrier. Unlike three-phonon processes, which scale as $O(N^2m^3)$ over a Brillouin zone grid of $N$ $\mathbf{q}$-points and $m$ branches, the third-order phase-space integration required for four-phonon matrix elements scales as $O(N^3m^4)$. This enhancement is dramatic for a typical $\mathbf{q}$-grid denser than 12 $\times$ 12 $\times$ 12. 

    To manage the heavy computational demands of four-phonon calculations, various acceleration strategies have been introduced, such as linear interpolation of mode-dependent scattering rates~\cite{4ph_2020_PRX}, machine learning acceleration~\cite{guo2023fast}, and random sampling of scattering processes~\cite{guo2024sampling}. However, these approaches have predominantly focused on evaluating the four-phonon scattering rates within the relaxation time approximation (RTA). For ultrahigh-thermal-conductivity materials, applied temperature gradient can drive phonon distributions significantly away from the equilibrium Bose-Einstein distribution. Because the RTA assumes each mode relaxes independently toward local equilibrium, it fails to capture the strong non-equilibrium distribution shifts and inter-mode exchange~\cite{BC2N,WU2024,Tesla_valve_PRB}. An accurate modeling of the thermal transport in these systems thus requires using scattering matrix to descirbe the phonon scatterings, which makes an efficient scheme to accelerate four-phonon scattering matrix calculations essential.
	
	In this work, we develop a Fourier interpolation scheme to dramatically accelerate four-phonon scattering matrix calculations without sacrificing physical precision. By exploiting the reciprocal-space smoothness of the quartic interaction matrix elements, our method evaluates the scattering matrix $A_{\lambda\lambda'}$ on a coarsened $\mathbf{k}$ mesh for $\lambda$ while maintaining $\lambda'$ on the dense mesh, and interpolates it onto dense grids using a two-step discrete Fourier transform. Benchmark calculations demonstrate up to a two-order-of-magnitude reduction in CPU time---achieving 150-fold speedup on an $18 \times 18 \times 18$ grid with relative thermal conductivity errors of only 3.5\%, or a 25-fold speedup with a reduced error of 0.25\%. This framework substantially lowers the heavy computational cost of four-phonon scattering matrix calculations, rendering exact four-phonon transport predictions using scattering matrix more accessible.
	
	\section{Method}\label{sec:method}
	
	\subsection{Phonon Transport and Lattice Thermal Conductivity}
	In crystalline solids, an applied temperature gradient $\nabla T$ perturbs the equilibrium phonon distribution, thereby driving a macroscopic heat flux. The lattice thermal conductivity tensor $\kappa^{\alpha\beta}$ along Cartesian directions $\alpha$ and $\beta$ can be determined from the phonon transport properties as
	\begin{equation}
		\kappa^{\alpha\beta} = \frac{1}{N} \sum_{\lambda} C_{\lambda} v_{\lambda}^{\alpha} F_{\lambda}^{\beta},
	\end{equation}
	where $N$ is the number of $\mathbf{q}$ points sampled in the Brillouin zone, and $\lambda \equiv (\mathbf{q}, s)$ denotes a specific phonon mode characterized by wave vector $\mathbf{q}$ and polarization branch $s$. Here, $C_{\lambda}$ is the volumetric specific heat, $\omega_{\lambda}$ is the phonon frequency, $n_{\lambda}^0$ is the equilibrium Bose-Einstein distribution function, and $v_{\lambda}^{\alpha}$ is the group velocity. The vector $\mathbf{F}_{\lambda}$ measures the deviation from equilibrium driven by $\nabla T$, which relates the deviational distribution function $\delta n_{\lambda} = n_{\lambda} - n_{\lambda}^0$ to the applied thermal gradient through $\delta n_{\lambda} = -\left({\partial n_{\lambda}^0}/{\partial T}\right) \mathbf{F}_{\lambda} \cdot \nabla T$. The $\mathbf{F}_{\lambda}$ can be determined from the phonon Boltzmann transport equation (BTE),
    \begin{equation}
        \mathbf{v}_{\lambda} \cdot \nabla T \frac{\partial n_{\lambda}}{\partial T} = \left(\frac{\partial n_{\lambda}}{\partial t}\right)_{\text{scatt}},
    \end{equation}
    where a heat flux driven by temperature gradient is balanced by phonon scatterings.

    When $\delta n_{\lambda}$ is sufficiently small, the phonon scatterings can be described by RTA, $(\partial n_{\lambda} / \partial t)_{\text{scatt}}=-\gamma_{\lambda}\delta n_{\lambda}$, where $\gamma_{\lambda}$ is the scattering rate of mode $\lambda$. However, in high-thermal-conductivity materials such as diamond, graphite, and boron arsenide, an applied temperature gradient $\nabla T$ induces substantial non-equilibrium population deviations $\delta n_{\lambda}$, causing the RTA to severely underestimate the lattice thermal conductivity, necessitating a more comprehensive description of phonon scattering using scattering matrix,
    \begin{equation}
	   \left(\frac{\partial n_{\lambda}}{\partial t}\right)_{\text{scattering}} = \sum_{\lambda'} \Omega_{\lambda\lambda'} \delta n_{\lambda'},
    \end{equation}
    where $\Omega_{\lambda\lambda'}$ is the scattering matrix quantifying the transition rate from $\lambda'$ to $\lambda$. The scattering matrix is constructed as the sum of all active scattering mechanisms,
    \begin{equation}
	    \Omega_{\lambda\lambda'} = \Omega_{\lambda\lambda'}^{(3\text{ph})} + \Omega_{\lambda\lambda'}^{(4\text{ph})} + \Omega_{\lambda\lambda'}^{(\text{iso})},
    \end{equation}
    where $\Omega_{\lambda\lambda'}^{(3\text{ph})}$, $\Omega_{\lambda\lambda'}^{(4\text{ph})}$, and $\Omega_{\lambda\lambda'}^{(\text{iso})}$ denote the three-phonon, four-phonon, and isotope scattering matrices, respectively.
	
	\subsection{Four-Phonon Scattering Matrix}
    The computation of $\Omega_{\lambda\lambda'}$ is a prerequisite for evaluating $\kappa^{\alpha\beta}$. The derivation of $\Omega_{\lambda\lambda'}$ via quantum perturbation theory has been established for both three and four phonon scatterings \cite{BC2N,ABMC,PhysRevB.88.045430}. Here, we focus specifically on the four-phonon scattering term,
    
	\begin{strip}
		\begin{equation}
			\left(\frac{\partial n_{\lambda}}{\partial t}\right)_{4\text{ph}}
			=
			\frac{1}{N^2}
			\frac{2\pi}{\hbar^2}
			\sum_{i=1}^{3}
			\sum_{\lambda_1\lambda_2\lambda_3}
			\left[
			\sum_{j=0}^{3}
			\theta(i+j-4)\mathcal{B}_j^{(i)}\delta n_{\lambda_j}
			\right]
			W_i^{\lambda\lambda_1\lambda_2\lambda_3}, \quad \mathcal{B}_j^{(i)} = \frac{ \displaystyle \prod_{k=0}^{3-i}\left(1+n_{\lambda_k}^{0}\right) \prod_{k=4-i}^{3}n_{\lambda_k}^{0} }{ n_{\lambda_j}^{0}\left(1+n_{\lambda_j}^{0}\right) },
            \label{scatt_4ph}
		\end{equation}
        \begin{equation}
			\begin{cases}
				W_1^{\lambda, \lambda_1, \lambda_2, \lambda_3} = \frac{1}{2}|V_4(\lambda, \lambda_1, \lambda_2, -\lambda_3)|^2 \delta(\omega_{\lambda} + \omega_{\lambda_1} + \omega_{\lambda_2} - \omega_{\lambda_3}), & \text{where } \mathbf{q}_3 = \mathbf{q} + \mathbf{q}_1 + \mathbf{q}_2, \\
				W_2^{\lambda, \lambda_1, \lambda_2, \lambda_3} = \frac{1}{2}|V_4(\lambda, \lambda_1, -\lambda_2, -\lambda_3)|^2 \delta(\omega_{\lambda} + \omega_{\lambda_1} - \omega_{\lambda_2} - \omega_{\lambda_3}), & \text{where } \mathbf{q}_3 = \mathbf{q} + \mathbf{q}_1 - \mathbf{q}_2, \\
				W_3^{\lambda, \lambda_1, \lambda_2, \lambda_3} = \frac{1}{6}|V_4(\lambda, -\lambda_1, -\lambda_2, -\lambda_3)|^2 \delta(\omega_{\lambda} - \omega_{\lambda_1} - \omega_{\lambda_2} - \omega_{\lambda_3}), & \text{where } \mathbf{q}_3 = \mathbf{q} - \mathbf{q}_1 - \mathbf{q}_2,
			\end{cases}
		\end{equation}		
        where $\lambda_0 \equiv \lambda$. $\theta(x) = -1$ for $x < 0$ and $\theta(x) = +1$ for $x \geq 0$.
	\end{strip}
	The quartic interaction matrix elements \\ $V_4(\lambda, \lambda_1, \lambda_2, \lambda_3)$ are determined by
	\begin{equation}
		V_4(\lambda, \lambda_1, \lambda_2, \lambda_3) = \left(\frac{\hbar}{2}\right)^{2} \frac{\Phi_4(\lambda, \lambda_1, \lambda_2, \lambda_3)}{\sqrt{\omega_{\lambda} \omega_{\lambda_1} \omega_{\lambda_2} \omega_{\lambda_3}}},
	\end{equation}
    where $\Phi_4(\lambda, \lambda_1, \lambda_2, \lambda_3)$ is the reciprocal-space fourth-order interatomic force constant (IFC), obtained from reduced-mass Fourier tranform of the real-space fourth-order IFCs,
    \begin{equation}
		\begin{aligned}
			\Phi_4(\lambda, \lambda_1, \lambda_2, \lambda_3) = \sum_{\{b, \mu\}} \frac{e^{b_1}_{\mu_1}(\lambda) e^{b_2}_{\mu_2}(\lambda_1) e^{b_3}_{\mu_3}(\lambda_2) e^{b_4}_{\mu_4}(\lambda_3)}{\sqrt{M_{b_1} M_{b_2} M_{b_3} M_{b_4}}} \\
			\times \sum_{l_2, l_3, l_4} \Phi_{\mu_1 \mu_2 \mu_3 \mu_4}(0b_1; l_2 b_2; l_3 b_3; l_4 b_4) \\
			\times \exp\left[ i \left( \mathbf{q}_1 \cdot \mathbf{r}(l_2) + \mathbf{q}_2 \cdot \mathbf{r}(l_3) + \mathbf{q}_3 \cdot \mathbf{r}(l_4) \right) \right],
		\end{aligned}
        \label{V4FT}
	\end{equation}
	where $\Phi_{\mu_1 \mu_2 \mu_3 \mu_4}(0b_1; l_2 b_2; l_3 b_3; l_4 b_4)$ is the real-space 4th-order IFC tensor among the atoms $\{b_i\}$ in the unit cells $\{l_i\}$ along orientations $\{\mu_i\}$ ($i=1,2,3,4$). $M_{b}$ is the atomic mass, and $e^b_{\mu}(\lambda)$ is the eigenvector.

    Evaluating the four-phonon scattering matrix is computationally demanding due to the vast number of interacting quartets $(\lambda, \lambda_1, \lambda_2, \lambda_3)$ that must be calculated. Although crystal symmetry and permutation symmetry substantially reduce the number of irreducible quartets, sampling dense target $\mathbf{q}$-meshes (typically denser than $12 \times 12 \times 12$) still yields an immense number of required quartets. For a Brillouin zone mesh sampled with $N$ $\mathbf{q}$-points and $m$ polarization branches, the computational complexity of three-phonon scattering scales as $O(N^2 m^3)$, whereas four-phonon scattering scales as $O(N^3 m^4)$. The large complexity of the four-phonon scattering imposes a heavy computational burden, necessitating an efficient acceleration strategy.
	
	\subsection{Acceleration Scheme for Computing Scattering Matrix}
    To tackle the challenge of calculating the four-phonon scattering matrix, we mitigate the computational burden by implementing a coarse-to-dense Fourier interpolation scheme. Rather than evaluating matrix elements directly over the complete dense $\mathbf{q}$-mesh $\mathcal{M}_d$ ($N_d \times N_d \times N_d$), four-phonon processes are directly computed only for primary wavevectors $\mathbf{q}_c$ sampled on a uniform coarse mesh $\mathcal{M}_c$ ($N_c \times N_c \times N_c$), where $N_c$ is an integer divisor of $N_d$.

    For mathematical convenience, we express the linearized BTE in terms of the energy deviation $\delta f_\lambda = \hbar\omega_\lambda \delta n_\lambda$,
    \begin{equation}
        \mathbf{v}_{\lambda} \cdot \nabla T \frac{\partial f^0_{\lambda}}{\partial T} = \sum_{\lambda'} A_{\lambda\lambda'} \delta f_{\lambda'},
    \end{equation}
    where $A_{\lambda\lambda'} = \omega_\lambda/{\omega_{\lambda'}} \Omega_{\lambda\lambda'}$ is the energy-exchange scattering matrix. Under microscopic reversibility, $A_{\lambda\lambda'}$ satisfies detailed balance,
    \begin{equation}
        A_{\lambda\lambda'} C_{\lambda'} = A_{\lambda'\lambda} C_{\lambda},
    \end{equation}
    where $C_\lambda$ is the volumetric specific heat.
    
\begin{figure}
        \centering
        \includegraphics{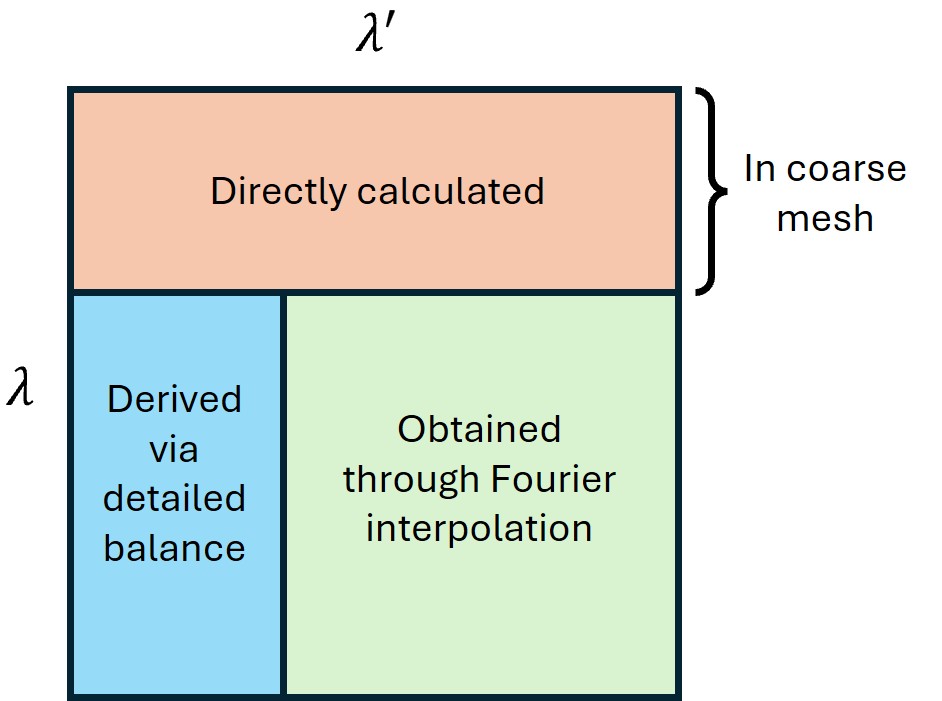}        
        \caption{Schematic illustration of the acceleration scheme for computing four-phonon scattering matrix elements at different subsets.}
        \label{fig:flow}
    \end{figure}

    As illustrated in Fig.~\ref{fig:flow}, the acceleration workflow consists of three steps: i) Directly calculate $A^{(\text{4ph})}_{\lambda\lambda'}$ for $(\lambda,\lambda') \in \mathcal{M}_c\times\mathcal{M}_d$; ii) Derive $A^{(\text{4ph})}_{\lambda\lambda'}$ for $(\lambda, \lambda')\in(\mathcal{M}_d-\mathcal{M}_c)\times\mathcal{M}_c$ via detailed balance; iii) Obtain $A^{(\text{4ph})}_{\lambda\lambda'}$ across the remaining subset through Fourier interpolation.

    Since the summation over $\lambda'$ spans the full domain $\mathcal{M}_d$ within the directly calculated block $\mathcal{M}_c \times \mathcal{M}_d$, the numerical accuracy of the Brillouin zone integration is maintained at the dense-mesh level.

    \subsection{Fourier Interpolation}

    To interpolate $A^{(\text{4ph})}_{\lambda\lambda'}$ from a coarse mesh to a dense mesh, we employ Fourier interpolation that exploits the smoothness of scattering matrix in reciprocal space. The interpolation procedure consists of two discrete Fourier transforms:
    
    \begin{enumerate}[1.]
        \item \textbf{Transform to Real Space:} For a given mode $\lambda$ and branch index $s'$, matrix elements $A_{\lambda s'}(\mathbf{q}'_c)$ on the coarse reciprocal mesh $\mathcal{M}_c$ are transformed to real-space supercell vectors $\mathbf{R}$,
        \begin{equation}
            \tilde A_{\lambda s'}(\mathbf{R}) = \frac{1}{N_c^3} \sum_{\mathbf{q}'_c \in \mathcal{M}_c} A_{\lambda s'}(\mathbf{q}'_c) e^{-i 2\pi \mathbf{q}'_c \cdot \mathbf{R}},
        \end{equation}
        where $\mathbf{q}'_c$ are reduced reciprocal wavevectors of $\lambda'$, and $\mathbf{R}=(n_x,n_y,n_z)$ represents integer lattice vectors in real space ($n_\alpha \in (-N_c/2, N_c/2]$).
    
        \item \textbf{Project to Dense Mesh:} The real-space $\tilde A_{\lambda s'}(\mathbf{R})$ is projected to the target dense mesh $\mathcal{M}_d$,
        \begin{equation}
            A_{\lambda s'}(\mathbf{q}'_d) = \sum_{\mathbf{R}} \tilde A_{\lambda s'}(\mathbf{R}) e^{+i 2\pi \mathbf{q}'_d \cdot \mathbf{R}}.
        \end{equation}
    \end{enumerate}

    The diagonal terms of $A^{(\text{4ph})}_{\lambda\lambda'}$ is determined by an individual Fourier interpolation.

    The physical foundation and numerical validity of Fourier interpolation rely on the smoothness of the scattering matrix in reciprocal space. Because the quartic interaction matrix elements $V_4$ stem from short-ranged real-space IFCs and enter reciprocal space via phase factors $e^{i\mathbf{q}\cdot\mathbf{r}}$ that vary continuously with wavevector $\mathbf{q}$ (Eq.~\eqref{V4FT}), the matrix elements $A_{\lambda s'}(\mathbf{q}')$ should vary smoothly and periodically across the Brillouin zones.

    By evaluating $A^{(\text{4ph})}_{\lambda\lambda'}$ on a coarse $(\lambda,\lambda') \in \mathcal{M}_c\times\mathcal{M}_d$ subspace followed by Fourier interpolation, the computational complexity is reduced by a factor of $(N_d/N_c)^3$, yielding a substantial speedup while preserving the numerical resolution of Brillouin zone integration at the dense-mesh level.

	\section{Computational Performance Benchmarking}\label{sec:comp}
    To evaluate the computational efficiency of our Fourier interpolation scheme, we present benchmarks on boron arsenide, a material in which four-phonon scatterings significantly reduce lattice thermal conductivity by approximately 40\% at room temperature \cite{BAs_2017_PRB,Science_Joon,Science_Fei,Sheng_Science,BAs_2019_NC}. Since this work focus specifically on accelerating four-phonon scattering matrix calculations, the calculation is benchmarked on isotopically pure boron arsenide, thereby eliminating isotope or defect scattering to isolate the intrinsic anharmonic scatterings.
    
	\subsection{Computational Settings}    
    The IFCs were obtained via the finite displacement method using density functional theory (DFT). An irreducible displacement set was generated for a 216-atom supercell, considering interaction ranges up to fifth- and second-nearest-neighboring atoms for third- and fourth-order IFCs, respectively. For each displaced configuration, interatomic forces were calculated by DFT. The IFCs were subsequently extracted by fitting the displacement--force datasets using the ALAMODE package~\cite{Tadano_2014}.
    
    DFT calculations were performed with a plane-wave basis set as implemented in the \textsc{Quantum ESPRESSO} package~\cite{QE_2009,QE_2017}. We employed projector-augmented wave pseudopotentials with the Perdew--Zunger exchange-correlation functional. The kinetic energy cutoff for electronic wavefunctions was set to $120\text{~Ry}$, and the convergence threshold for self-consistency was $10^{-11}$. A $2 \times 2 \times 2$ Monkhorst--Pack $k$-point grid was used for the supercell calculations.

	\subsection{Computational Cost Comparison: Direct vs. Interpolation}

    \begin{figure}
        \centering
        \includegraphics[width=\linewidth]{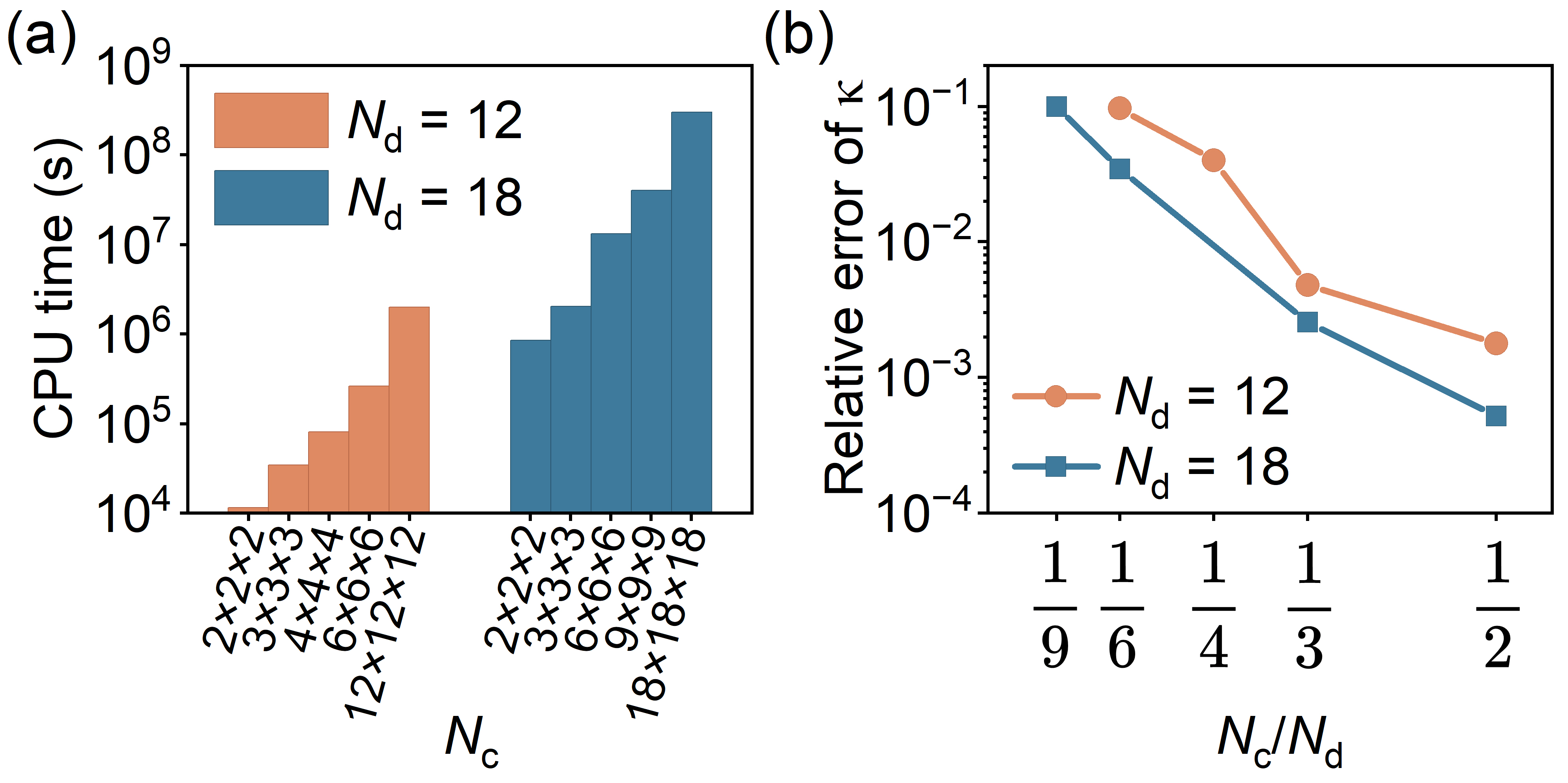}
        \caption{\textbf{Performance benchmark and accuracy validation of the Fourier interpolation scheme for lattice thermal conductivity at 300 K.} (a)~Computational expense (CPU time in seconds) for evaluating the four-phonon scattering matrix $A^{(\text{4ph})}_{\lambda\lambda'}$ as a function of coarse mesh dimension $N_c$ on dense grids of $N_d = 12$ and $N_d = 18$, where $N_c = N_d$ represents the direct calculation without accelerated by interpolation. (b)~Relative error of the calculated lattice thermal conductivity as a function of the mesh ratio $N_c / N_d$. The relative error is defined as $|\kappa_{\text{interpolated}}-\kappa_{\text{direct}}|/\kappa_{\text{direct}}$, where $\kappa_{\text{direct}}$ and $\kappa_{\text{interpolated}}$ are lattice thermal conductivity calculated using directly-derived and Fourier-interpolated four-phonon scattering matrices, respectively.}        
        \label{fig:performance}
    \end{figure}

    To assess the computational efficiency and numerical accuracy of the Fourier interpolation scheme, we benchmarked the lattice thermal conductivity calculated on $18 \times 18 \times 18$ and $12 \times 12 \times 12$ $\mathbf{q}$-grids across various coarse grid dimensions. Figure~\ref{fig:performance}(a) demonstrates the total CPU time, defined as the wall-clock time multiplied by the number of parallel computing cores. Calculations for the $18 \times 18 \times 18$ grid were performed on an Intel Xeon E5-2695 v3 (Haswell) processor using 28 parallel cores, whereas the $12 \times 12 \times 12$ grid calculations were performed on an AMD EPYC 7742 processor using 8 parallel cores. Direct evaluation of the four-phonon scattering matrix on the $18 \times 18 \times 18$ grid demands prohibitive computational resources, requiring over $3 \times 10^8$ seconds of CPU time. In contrast, evaluating the matrix on a coarse mesh followed by Fourier interpolation reduces the total computational cost by one or two orders of magnitude. Figure~\ref{fig:performance}(b) shows the relative error of $\kappa$ at $300\text{~K}$ as a function of the grid ratio $N_c / N_d$. The relative error is estimated as $|\kappa_{\text{interpolated}}-\kappa_{\text{direct}}|/\kappa_{\text{direct}}$, where $\kappa_{\text{direct}}$ and $\kappa_{\text{interpolated}}$ are lattice thermal conductivity calculated using directly-derived and Fourier-interpolated four-phonon scattering matrices, respectively. For the $18 \times 18 \times 18$ grid, using a $3 \times 3 \times 3$ coarse mesh accelerates the calculation by approximately 150-fold while incurring a relative error of only 3.5\%; increasing the coarse mesh to $6 \times 6 \times 6$ reduces the speedup to 25-fold but yields an exceptionally low relative error of 0.25\%. This favorable balance between speedup and precision demonstrates the high effectiveness of the Fourier interpolation framework.

    \begin{figure}
        \centering
        \includegraphics[width=\linewidth]{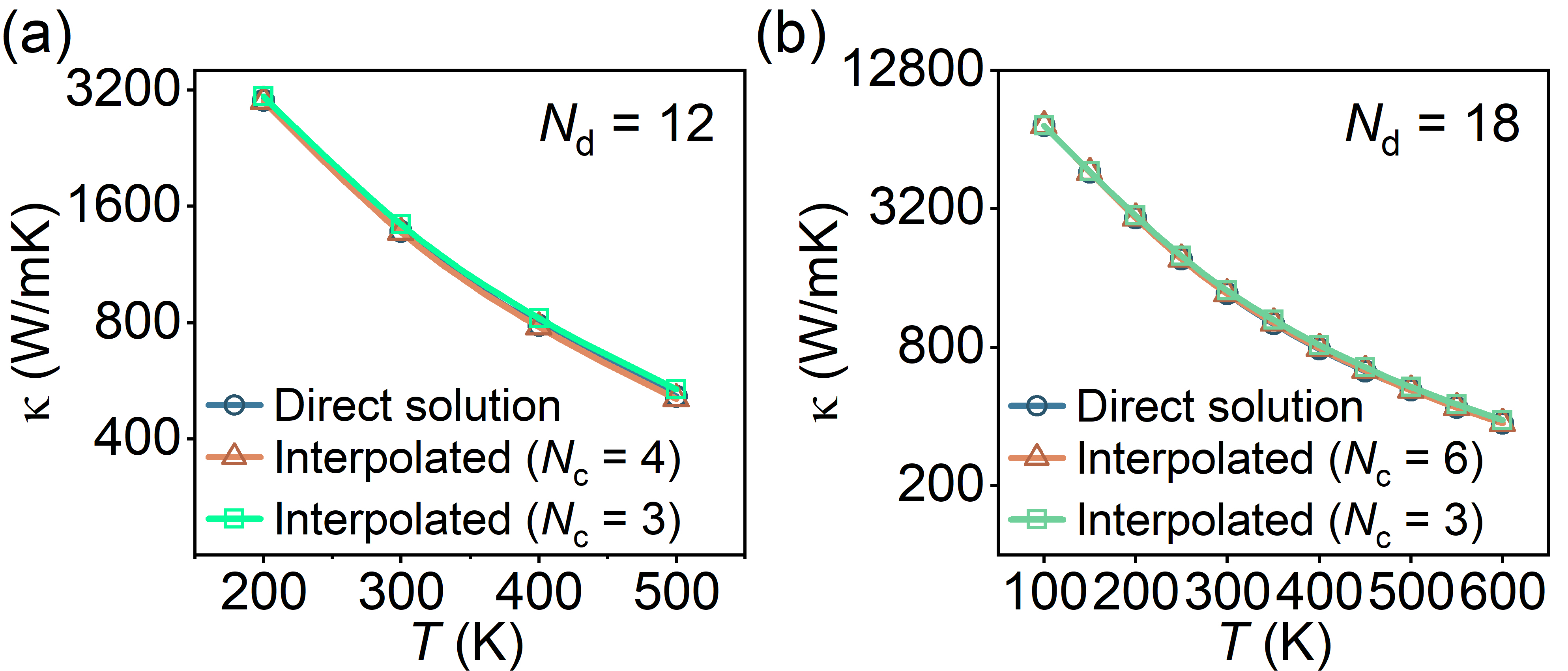}
        \caption{Comparison of temperature-dependent lattice thermal conductivity between results using the directly calculated and the Fourier-interpolated four-phonon scattering matrix for (a)~$N_d = 12$ and (b)~$N_d = 18$.}
        \label{fig:temperature}
    \end{figure}    

    Figures~\ref{fig:temperature} compare the temperature-dependent lattice thermal conductivity calculated using directly-derived versus Fourier-interpolated four-phonon scattering matrices for dense grids of $12 \times 12 \times 12$ and $18 \times 18 \times 18$, respectively. Across the entire temperature range, the Fourier-interpolated $\kappa$ exhibit excellent quantitative agreement with the direct calculations over the entire calculated temperature ranges, even with mesh coarsening ratios up to $N_d/N_c = 6$. This confirms that the Fourier interpolation scheme faithfully preserves the scattering matrix, achieving substantial computational acceleration without sacrificing predictive accuracy.
	
	\section{Conclusion}\label{sec:conclusion}
    In summary, we have developed an efficient Fourier interpolation framework to accelerate first-principles four-phonon scattering matrix calculations. Our scheme evaluates the four-phonon scattering matrix on a coarse $\mathbf{q}$ mesh and interpolates it onto dense grids using a two-step discrete Fourier transform paired with detailed balance. Benchmark calculations on isotopically pure boron arsenide demonstrate up to a two-order-of-magnitude reduction in CPU time with negligible precision loss---achieving 150-fold ($N_c = 3$) and 25-fold ($N_c = 6$) speedups on an $18 \times 18 \times 18$ grid with relative errors in thermal conductivity of only 3.5\% and 0.25\%, respectively. Across 100~K to 600~K, the temperature-dependent thermal conductivity using interpolated four-phonon scattering matrix exhibits excellent quantitative agreement with direct calculations. By drastically lowering the computational cost without sacrificing physical fidelity, this framework renders efficient four-phonon scattering matrix calculations, which significantly accelerates thermal transport calculations for materials with large acoustic–optical phonon energy gaps, strong anharmonicity, or operated at ultrahigh temperatures.
    
	\section*{Declaration of Competing Interest}
	The authors declare that they have no known competing financial interests or personal relationships that could have appeared to influence the work reported in this paper.
	
	\section*{Data Availability}
	The raw data and interpolation scripts generated during the current study are available from the corresponding author upon reasonable request.
	
	\section*{Acknowledgments}
	This work used Bridges-2 at Pittsburgh Supercomputing Center through allocation PHY230112 from the Advanced Cyberinfrastructure Coordination Ecosystem: Services \& Support program, which is supported by National Science Foundation grants \#2138259, \#2138286, \#2138307, \#2137603, and \#2138296.
	
	\bibliographystyle{elsarticle-num}
	
	\bibliography{ref}

\begin{thebibliography}{10}
\expandafter\ifx\csname url\endcsname\relax
  \def\url#1{\texttt{#1}}\fi
\expandafter\ifx\csname urlprefix\endcsname\relax\def\urlprefix{URL }\fi
\expandafter\ifx\csname href\endcsname\relax
  \def\href#1#2{#2} \def\path#1{#1}\fi

\bibitem{BAs_2017_PRB}
T.~Feng, L.~Lindsay, X.~Ruan, \href{https://link.aps.org/doi/10.1103/PhysRevB.96.161201}{Four-phonon scattering significantly reduces intrinsic thermal conductivity of solids}, Phys. Rev. B 96 (2017) 161201(R).
\newblock \href {https://doi.org/10.1103/PhysRevB.96.161201} {\path{doi:10.1103/PhysRevB.96.161201}}.
\newline\urlprefix\url{https://link.aps.org/doi/10.1103/PhysRevB.96.161201}

\bibitem{LINDSAY2018}
L.~Lindsay, C.~Hua, X.~Ruan, S.~Lee, \href{https://www.sciencedirect.com/science/article/pii/S254252931830141X}{Survey of ab initio phonon thermal transport}, Mater. Today Phys. 7 (2018) 106--120.
\newblock \href {https://doi.org/10.1016/j.mtphys.2018.11.008} {\path{doi:10.1016/j.mtphys.2018.11.008}}.
\newline\urlprefix\url{https://www.sciencedirect.com/science/article/pii/S254252931830141X}

\bibitem{JAP2019}
A.~J.~H. McGaughey, A.~Jain, H.-Y. Kim, B.~Fu, \href{https://doi.org/10.1063/1.5064602}{Phonon properties and thermal conductivity from first principles, lattice dynamics, and the boltzmann transport equation}, J. Appl. Phys. 125~(1) (2019) 011101.
\newblock \href {https://doi.org/10.1063/1.5064602} {\path{doi:10.1063/1.5064602}}.
\newline\urlprefix\url{https://doi.org/10.1063/1.5064602}

\bibitem{ASME}
C.~Su, H.~Wu, L.~Dai, Z.~Zhang, S.~Li, Y.~Hu, \href{https://doi.org/10.1115/1.4066973}{Nonclassical heat transfer and recent progress}, ASME J. Heat Mass Transf. 147~(3) (2024) 032502.
\newblock \href {https://doi.org/10.1115/1.4066973} {\path{doi:10.1115/1.4066973}}.
\newline\urlprefix\url{https://doi.org/10.1115/1.4066973}

\bibitem{PhysRevB.100.245203}
X.~Yang, T.~Feng, J.~Li, X.~Ruan, \href{https://link.aps.org/doi/10.1103/PhysRevB.100.245203}{Stronger role of four-phonon scattering than three-phonon scattering in thermal conductivity of iii-v semiconductors at room temperature}, Phys. Rev. B 100 (2019) 245203.
\newblock \href {https://doi.org/10.1103/PhysRevB.100.245203} {\path{doi:10.1103/PhysRevB.100.245203}}.
\newline\urlprefix\url{https://link.aps.org/doi/10.1103/PhysRevB.100.245203}

\bibitem{4ph_2020_PRX}
N.~K. Ravichandran, D.~Broido, \href{https://link.aps.org/doi/10.1103/PhysRevX.10.021063}{Phonon-phonon interactions in strongly bonded solids: Selection rules and higher-order processes}, Phys. Rev. X 10 (2020) 021063.
\newblock \href {https://doi.org/10.1103/PhysRevX.10.021063} {\path{doi:10.1103/PhysRevX.10.021063}}.
\newline\urlprefix\url{https://link.aps.org/doi/10.1103/PhysRevX.10.021063}

\bibitem{PhysRevX.10.041029}
Y.~Xia, V.~I. Hegde, K.~Pal, X.~Hua, D.~Gaines, S.~Patel, J.~He, M.~Aykol, C.~Wolverton, \href{https://link.aps.org/doi/10.1103/PhysRevX.10.041029}{High-throughput study of lattice thermal conductivity in binary rocksalt and zinc blende compounds including higher-order anharmonicity}, Phys. Rev. X 10 (2020) 041029.
\newblock \href {https://doi.org/10.1103/PhysRevX.10.041029} {\path{doi:10.1103/PhysRevX.10.041029}}.
\newline\urlprefix\url{https://link.aps.org/doi/10.1103/PhysRevX.10.041029}

\bibitem{BAs_2013_PRL}
L.~Lindsay, D.~A. Broido, T.~L. Reinecke, \href{https://link.aps.org/doi/10.1103/PhysRevLett.111.025901}{First-principles determination of ultrahigh thermal conductivity of boron arsenide: A competitor for diamond?}, Phys. Rev. Lett. 111 (2013) 025901.
\newblock \href {https://doi.org/10.1103/PhysRevLett.111.025901} {\path{doi:10.1103/PhysRevLett.111.025901}}.
\newline\urlprefix\url{https://link.aps.org/doi/10.1103/PhysRevLett.111.025901}

\bibitem{TaN_2021_PRL}
A.~Kundu, X.~Yang, J.~Ma, T.~Feng, J.~Carrete, X.~Ruan, G.~K.~H. Madsen, W.~Li, \href{https://link.aps.org/doi/10.1103/PhysRevLett.126.115901}{Ultrahigh thermal conductivity of $\ensuremath{\theta}$-phase tantalum nitride}, Phys. Rev. Lett. 126 (2021) 115901.
\newblock \href {https://doi.org/10.1103/PhysRevLett.126.115901} {\path{doi:10.1103/PhysRevLett.126.115901}}.
\newline\urlprefix\url{https://link.aps.org/doi/10.1103/PhysRevLett.126.115901}

\bibitem{PbTe_2018_APL}
Y.~Xia, \href{https://doi.org/10.1063/1.5040887}{Revisiting lattice thermal transport in pbte: The crucial role of quartic anharmonicity}, Appl. Phys. Lett. 113~(7) (2018) 073901.
\newblock \href {https://doi.org/10.1063/1.5040887} {\path{doi:10.1063/1.5040887}}.
\newline\urlprefix\url{https://doi.org/10.1063/1.5040887}

\bibitem{YiXia_2020_PRL}
Y.~Xia, K.~Pal, J.~He, V.~Ozoli{\ifmmode \mbox{\c{n}}\else \c{n}\fi{}}{\ifmmode \check{s}\else \v{s}\fi{}}, C.~Wolverton, \href{https://link.aps.org/doi/10.1103/PhysRevLett.124.065901}{Particlelike phonon propagation dominates ultralow lattice thermal conductivity in crystalline ${\mathrm{tl}}_{3}{\mathrm{vse}}_{4}$}, Phys. Rev. Lett. 124 (2020) 065901.
\newblock \href {https://doi.org/10.1103/PhysRevLett.124.065901} {\path{doi:10.1103/PhysRevLett.124.065901}}.
\newline\urlprefix\url{https://link.aps.org/doi/10.1103/PhysRevLett.124.065901}

\bibitem{4ph_2016_PRB}
T.~Feng, X.~Ruan, \href{https://link.aps.org/doi/10.1103/PhysRevB.93.045202}{Quantum mechanical prediction of four-phonon scattering rates and reduced thermal conductivity of solids}, Phys. Rev. B 93 (2016) 045202.
\newblock \href {https://doi.org/10.1103/PhysRevB.93.045202} {\path{doi:10.1103/PhysRevB.93.045202}}.
\newline\urlprefix\url{https://link.aps.org/doi/10.1103/PhysRevB.93.045202}

\bibitem{guo2023fast}
Z.~Guo, P.~Roy~Chowdhury, Z.~Han, Y.~Sun, D.~Feng, G.~Lin, X.~Ruan, \href{https://www.nature.com/articles/s41524-023-01020-9}{Fast and accurate machine learning prediction of phonon scattering rates and lattice thermal conductivity}, npj Comput. Mater. 9~(95) (2023) 95.
\newblock \href {https://doi.org/10.1038/s41524-023-01020-9} {\path{doi:10.1038/s41524-023-01020-9}}.
\newline\urlprefix\url{https://www.nature.com/articles/s41524-023-01020-9}

\bibitem{guo2024sampling}
Z.~Guo, Z.~Han, D.~Feng, G.~Lin, X.~Ruan, \href{https://www.nature.com/articles/s41524-024-01215-8}{Sampling-accelerated prediction of phonon scattering rates for converged thermal conductivity and radiative properties}, npj Comput. Mater. 10~(31) (2024) 31.
\newblock \href {https://doi.org/10.1038/s41524-024-01215-8} {\path{doi:10.1038/s41524-024-01215-8}}.
\newline\urlprefix\url{https://www.nature.com/articles/s41524-024-01215-8}

\bibitem{BC2N}
H.~Wu, H.~Fan, Y.~Hu, \href{https://link.aps.org/doi/10.1103/PhysRevB.103.L041203}{Ab initio determination of ultrahigh thermal conductivity in ternary compounds}, Phys. Rev. B 103 (2021) L041203.
\newblock \href {https://doi.org/10.1103/PhysRevB.103.L041203} {\path{doi:10.1103/PhysRevB.103.L041203}}.
\newline\urlprefix\url{https://link.aps.org/doi/10.1103/PhysRevB.103.L041203}

\bibitem{WU2024}
H.~Wu, Y.~Hu, \href{https://www.sciencedirect.com/science/article/pii/S001793102301133X}{Ab initio investigations on hydrodynamic phonon transport: From diffusion to convection}, Int. J. Heat Mass Transf. 220 (2024) 124988.
\newblock \href {https://doi.org/https://doi.org/10.1016/j.ijheatmasstransfer.2023.124988} {\path{doi:https://doi.org/10.1016/j.ijheatmasstransfer.2023.124988}}.
\newline\urlprefix\url{https://www.sciencedirect.com/science/article/pii/S001793102301133X}

\bibitem{Tesla_valve_PRB}
H.~Wu, Y.~Hu, \href{https://link.aps.org/doi/10.1103/bgr6-wryy}{Fundamental limit of phonon tesla valve for heat rectification from first principles}, Phys. Rev. Appl. 25 (2026) 054043.
\newblock \href {https://doi.org/10.1103/bgr6-wryy} {\path{doi:10.1103/bgr6-wryy}}.
\newline\urlprefix\url{https://link.aps.org/doi/10.1103/bgr6-wryy}

\bibitem{ABMC}
C.~D. Landon, N.~G. Hadjiconstantinou, \href{https://doi.org/10.1063/1.4898090}{Deviational simulation of phonon transport in graphene ribbons with ab initio scattering}, J. Appl. Phys. 116~(16) (2014) 163502.
\newblock \href {https://doi.org/10.1063/1.4898090} {\path{doi:10.1063/1.4898090}}.
\newline\urlprefix\url{https://doi.org/10.1063/1.4898090}

\bibitem{PhysRevB.88.045430}
G.~Fugallo, M.~Lazzeri, L.~Paulatto, F.~Mauri, \href{https://link.aps.org/doi/10.1103/PhysRevB.88.045430}{Ab initio variational approach for evaluating lattice thermal conductivity}, Phys. Rev. B 88 (2013) 045430.
\newblock \href {https://doi.org/10.1103/PhysRevB.88.045430} {\path{doi:10.1103/PhysRevB.88.045430}}.
\newline\urlprefix\url{https://link.aps.org/doi/10.1103/PhysRevB.88.045430}

\bibitem{Science_Joon}
J.~S. Kang, M.~Li, H.~Wu, H.~Nguyen, Y.~Hu, \href{https://www.science.org/doi/abs/10.1126/science.aat5522}{Experimental observation of high thermal conductivity in boron arsenide}, Science 361 (2018) 575--578.
\newblock \href {https://doi.org/10.1126/science.aat5522} {\path{doi:10.1126/science.aat5522}}.
\newline\urlprefix\url{https://www.science.org/doi/abs/10.1126/science.aat5522}

\bibitem{Science_Fei}
F.~Tian, B.~Song, X.~Chen, N.~K. Ravichandran, Y.~Lv, K.~Chen, S.~Sullivan, J.~Kim, Y.~Zhou, T.-H. Liu, M.~Goni, Z.~Ding, J.~Sun, G.~A. G.~U. Gamage, H.~Sun, H.~Ziyaee, S.~Huyan, L.~Deng, J.~Zhou, A.~J. Schmidt, S.~Chen, C.-W. Chu, P.~Y. Huang, D.~Broido, L.~Shi, G.~Chen, Z.~Ren, \href{https://www.science.org/doi/abs/10.1126/science.aat7932}{Unusual high thermal conductivity in boron arsenide bulk crystals}, Science 361 (2018) 582--585.
\newblock \href {https://doi.org/10.1126/science.aat7932} {\path{doi:10.1126/science.aat7932}}.
\newline\urlprefix\url{https://www.science.org/doi/abs/10.1126/science.aat7932}

\bibitem{Sheng_Science}
S.~Li, Q.~Zheng, Y.~Lv, X.~Liu, X.~Wang, P.~Y. Huang, D.~G. Cahill, B.~Lv, \href{https://www.science.org/doi/abs/10.1126/science.aat8982}{High thermal conductivity in cubic boron arsenide crystals}, Science 361 (2018) 579--581.
\newblock \href {https://doi.org/10.1126/science.aat8982} {\path{doi:10.1126/science.aat8982}}.
\newline\urlprefix\url{https://www.science.org/doi/abs/10.1126/science.aat8982}

\bibitem{BAs_2019_NC}
N.~K. Ravichandran, D.~Broido, \href{https://www.nature.com/articles/s41467-019-08713-0}{Non-monotonic pressure dependence of the thermal conductivity of boron arsenide}, Nat. Commun. 10 (2019) 827.
\newblock \href {https://doi.org/10.1038/s41467-019-08713-0} {\path{doi:10.1038/s41467-019-08713-0}}.
\newline\urlprefix\url{https://www.nature.com/articles/s41467-019-08713-0}

\bibitem{Tadano_2014}
T.~Tadano, Y.~Gohda, S.~Tsuneyuki, \href{https://doi.org/10.1088/0953-8984/26/22/225402}{Anharmonic force constants extracted from first-principles molecular dynamics: applications to heat transfer simulations}, J. Phys. Condens. Matter 26~(22) (2014) 225402.
\newblock \href {https://doi.org/10.1088/0953-8984/26/22/225402} {\path{doi:10.1088/0953-8984/26/22/225402}}.
\newline\urlprefix\url{https://doi.org/10.1088/0953-8984/26/22/225402}

\bibitem{QE_2009}
P.~Giannozzi, S.~Baroni, N.~Bonini, M.~Calandra, R.~Car, C.~Cavazzoni, D.~Ceresoli, G.~L. Chiarotti, M.~Cococcioni, I.~Dabo, A.~Dal~Corso, S.~de~Gironcoli, S.~Fabris, G.~Fratesi, R.~Gebauer, U.~Gerstmann, C.~Gougoussis, A.~Kokalj, M.~Lazzeri, L.~Martin-Samos, N.~Marzari, F.~Mauri, R.~Mazzarello, S.~Paolini, A.~Pasquarello, L.~Paulatto, C.~Sbraccia, S.~Scandolo, G.~Sclauzero, A.~P. Seitsonen, A.~Smogunov, P.~Umari, R.~M. Wentzcovitch, \href{https://doi.org/10.1088/0953-8984/21/39/395502}{Quantum espresso: a modular and open-source software project for quantum simulations of materials}, J. Phys. Condens. Matter 21~(39) (2009) 395502.
\newblock \href {https://doi.org/10.1088/0953-8984/21/39/395502} {\path{doi:10.1088/0953-8984/21/39/395502}}.
\newline\urlprefix\url{https://doi.org/10.1088/0953-8984/21/39/395502}

\bibitem{QE_2017}
P.~Giannozzi, O.~Andreussi, T.~Brumme, O.~Bunau, M.~Buongiorno~Nardelli, M.~Calandra, R.~Car, C.~Cavazzoni, D.~Ceresoli, M.~Cococcioni, N.~Colonna, I.~Carnimeo, A.~Dal~Corso, S.~de~Gironcoli, P.~Delugas, R.~A. DiStasio, A.~Ferretti, A.~Floris, G.~Fratesi, G.~Fugallo, R.~Gebauer, U.~Gerstmann, F.~Giustino, T.~Gorni, J.~Jia, M.~Kawamura, H.-Y. Ko, A.~Kokalj, E.~Küçükbenli, M.~Lazzeri, M.~Marsili, N.~Marzari, F.~Mauri, N.~L. Nguyen, H.-V. Nguyen, A.~Otero-de-la Roza, L.~Paulatto, S.~Poncé, D.~Rocca, R.~Sabatini, B.~Santra, M.~Schlipf, A.~P. Seitsonen, A.~Smogunov, I.~Timrov, T.~Thonhauser, P.~Umari, N.~Vast, X.~Wu, S.~Baroni, \href{https://doi.org/10.1088/1361-648X/aa8f79}{Advanced capabilities for materials modelling with quantum espresso}, J. Phys. Condens. Matter 29~(46) (2017) 465901.
\newblock \href {https://doi.org/10.1088/1361-648X/aa8f79} {\path{doi:10.1088/1361-648X/aa8f79}}.
\newline\urlprefix\url{https://doi.org/10.1088/1361-648X/aa8f79}

\end{thebibliography}
	
\end{document}